\documentclass[]{aastex701}

\begin{document}

\title{Night-to-Night Radial Velocity Stability of the GHOST Spectrograph at Gemini South}

\correspondingauthor{Henrique Reggiani - hreggiani@gmail.com}
\author[orcid=0000-0001-6533-6179]{Henrique Reggiani}
\affiliation{NSF NOIRLab, Casilla 603, La Serena, Chile}
\email{hreggiani@gmail.com}

\author[orcid=0000-0001-7518-1393]{Roque Ruiz-Carmona}
\affiliation{Gemini South, Gemini Observatory, NSF NOIRLab, Casilla 603, La Serena, Chile}
\email{roque.ruiz@noirlab.edu}

\author[orcid=0000-0003-4479-1265]{Vinicius Placco}
\affiliation{NSF NOIRLab, Tucson, AZ 85719, USA}
\email{vinicius.placco@noirlab.edu}

\author[orcid=0000-0003-2530-3000]{Jeong-Eun Heo}
\affiliation{Gemini South, Gemini Observatory, NSF NOIRLab, Casilla 603, La Serena, Chile}
\email{Jeong-Eun.Heo@noirlab.edu}

\author[orcid=0000-0002-8744-803X]{Cinthya Rodriguez}
\affiliation{Gemini South, Gemini Observatory, NSF NOIRLab, Casilla 603, La Serena, Chile}
\email{cinthya.rodriguez@noirlab.edu}

\author[]{Manuel Gomez-Jimenez}
\affiliation{Gemini South, Gemini Observatory, NSF NOIRLab, Casilla 603, La Serena, Chile}
\altaffiliation{Vera C. Rubin Observatory, Avenida Juan Cisternas 1500, La Serena, Chile}
\email{manuel.gomez@noirlab.edu}

\author[0000-0001-9796-2158]{Emily Deibert}
\affiliation{Waterloo Centre for Astrophysics, University of Waterloo, Waterloo, Ontario N2L 3G1, Canada}
\email{emily.deibert@uwaterloo.ca}

\author[orcid=0000-0002-5084-168X]{Eder Martioli}
\affiliation{Laborat\'orio Nacional de Astrof\'isica, Rua Estados Unidos 154, 37504-364 Itajub\'a, MG, Brazil}
\email{emartioli@lna.br}

\author[]{Venu Kalari}
\affiliation{Gemini South, Gemini Observatory, NSF NOIRLab, Casilla 603, La Serena, Chile}
\email{venu.kalari@noirlab.edu}

\author[orcid=0000-0003-1033-4402]{Joanna Thomas-Osip}
\affiliation{Gemini South, Gemini Observatory, NSF NOIRLab, Casilla 603, La Serena, Chile}
\email{joanna.thomas@noirlab.edu}
\begin{abstract}

In this paper, we describe a monitoring of the night-to-night variation of two Radial Velocity Standard stars taken with the Gemini High-resolution Optical SpecTrograph (GHOST). We obtained data of two standard stars from October 2024 to July 2026. Upon discovering a discrepancy between the observed radial velocity (RV) stability and that reported from earlier, timeline-limited commissioning data, we proposed an observational campaign to provide RV standards as calibrators for Principal Investigators (PIs) using the instrument to obtain RV data. We tried to correlate the observed RV variations with data from the cameras' temperature, ARC variations, and other parameters; from our analysis, the variations are dominated (or caused) by pressure-driven internal drift. The data show that the instrument is (conservatively) RV stable at the $150/200 \ \mathrm{m\,s^{-1}}$ level in the High and Standard resolution modes, respectively. To improve beyond that requires observing an RV standard star for data calibration. Our final conclusion is that the instrument is currently performing as expected or better than expected for all proposed science cases in the Standard and High-resolution modes for which GHOST was designed.

\end{abstract}

\keywords{\uat{Radial Velocity}{1332} --- \uat{Spectroscopy}{1558}}


\section{Introduction}
\label{sect:intro}  
The Gemini High-resolution Optical SpecTrograph (GHOST), installed at the Cassegrain unit of the Gemini South 8.1m telescope, is a bench spectrograph with two arms, covering the full optical range (347 - 1060 nm for optimal performance), designed for science cases such as measurements of chemical abundances of faint, metal-poor stars; studies of nearby dwarf galaxies; follow-up of low resolution or photometrically selected targets; observations of exoplanetary atmospheres through transit spectroscopy; high-resolution observations of extragalactic systems; follow-up of transients; and radial velocity measurements for exoplanet detection. GHOST has been in regular operation as an observatory instrument since the 2024A semester (February 1st, 2024). Its design and first results from commissioning are described in detail at \cite{Ireland:2012SPIE.8446E..29I,Ireland:2014SPIE.9147E..1JI,McConnachie:2022NatAs...6.1491M,McConnachie:2024PASP..136c5001M,Kalari:2024AJ....168..208K}. The quality of GHOST data and usage is also described in the science verification run (\href{https://www.gemini.edu/instrumentation/ghost/ghost-system-verification}{SV}). Since the SV run, over 20 papers have been published using GHOST data, showing the community's growing interest in the instrument. 

Early data, taken during commissioning, indicated that the instrument has a radial velocity (RV) precision of $150 \ \mathrm{m\,s^{-1}}$ and $50 \ \mathrm{m\,s^{-1}}$ for Standard and High-Resolution modes \citep[resolving powers of $\rm{R}=56,000$ and $\rm{R}=76,000$ respectively,][]{Kalari:2024AJ....168..208K}. The Precision Radial Velocity (PRV) mode, which could reach a RV precision of $1 \ - \ 10 \ \mathrm{m\,s^{-1}}$, has not yet been commissioned \citep{Kalari2:2024SPIE13096E..28K}. The Standard and High-resolution modes, as currently commissioned, use the Gemini Calibration unit (GCAL) ThAr lamp for the spectrograph's wavelength solution. A mirror is inserted to send light from GCAL to the GHOST's fibers at the Cassegrain unit. 

As a stabilized spectrograph with a considerable number of users requesting time to work on RV measurements, it is important to provide the most up-to-date information on the RV stability (we define stability as the night-to-night zero point variation after data reduction) of GHOST's reduced data provided via the Gemini Archive. Therefore, to better understand GHOST's capabilities, we have analyzed data from RV standard stars to characterize night-to-night variability in the wavelength solution and to provide the community with the most up-to-date data, so that PIs can make the best use of their GHOST data. In Section \ref{sec:methods} we discuss the analysis of the RV standards; in Section \ref{sec:results} we present the RV calculations and results; in Section \ref{sec:disc} we briefly discuss our efforts to understand the sources of the observed variability; and in Section \ref{sec:conc} we conclude with important remarks for the users of the instrument.

\section{Methodology}
\label{sec:methods}
As part of the instrument monitoring procedure, the GHOST science team took observations of RV standards during commissioning and regularly takes spectra of RV standards as part of the back-to-sky checks procedures. The back-to-sky check RV standards are intended to assess whether the instrument is producing reduced spectra of the same quality (considering weather variations) and with a good wavelength calibration, within the expected parameters of the instrument, as described in \cite{Kalari:2024AJ....168..208K}, when the instrument is removed and repositioned into the telescope. We selected the RV standard stars using the Gaia DR2 standard RV stars catalog \citep{Soubiran:2018A&A...616A...7S}. We selected stars that are close to circumpolar at Gemini South on Cerro Pachón, allowing us to measure the same target for a large portion of the year, with V magnitudes lower than 7 mag to ensure short exposure times to obtain spectra of signal-to-noise ratio $\rm{SNR}\approx100$ at 600~nm, and that had stellar parameters near solar (due to our choice of linelist). Exposure times were calculated using GHOST's ETC (https://www.gemini.edu/instrumentation/ghost/exposure-time-estimation) to obtain a minimum $\rm{SNR}\approx100$ at 600~nm. We selected HD~65907 ($\mathrm{V_{mag}}=5.6$, $\mathrm{T}_{eff}=5990$ K, log$g=4.52$, [Fe/H]$=-0.3$) and HIP~079636 ($\mathrm{V_{mag}}=7.8$, $\mathrm{T}_{eff}=5990$ K, log$g=4.51$, [Fe/H]$=-0.04$). During our observations, we preferred HD~65907 because it had been observed since 2024 and had a longer baseline of observations.

Using the Standard Resolution mode, from October 2024 to January 2026, we observed 68 individual spectra of HD 65907 over 13 nights and 9 spectra of HIP 079636 in a single night. Using the High Resolution mode, we observed 54 individual spectra of HD~65907 over 12 nights and 6 individual spectra of HIP 079636 over 2 nights. 

All these spectra were then reduced using the \texttt{DRAGONS} pipeline \citep{Labrie:2023RNAAS...7..214L}, following the same procedure outlined in \cite{Placco:2024RNAAS...8..312P}, with one key difference: while typical reductions include an ARC taken in the morning following the observation and one ARC from the previous morning, our reduction only used the ARC taken in the morning following the observation of the standard star. We did this to ensure that there were no biases or uncertainties in the wavelength calibration due to atmospheric, temperature, or instrumental changes from one day to another. This was done to guarantee greater control over the results and to be able to more easily identify (if possible) any source of variations (if any) in the day-to-day instrument health and RV stability. While this provides somewhat more control, and is suited given that Observatory Standard procedure is to observe a set of ARCS in the morning calibrations, we do acknowledge a limitation of the present study: a single arc frame taken in the morning, not directly after science, was used to reduce the data, and it may be unable to rule out potential systematics caused by instrumental flexure or thermal/pressure stability, differences in fibre injection, and in the absolute wavelength solution in the measured RV values. For such an analysis, ARCS taken immediately after the science observation would be necessary. We, again, outline that this was not done here, as the goal of the paper is to provide the users with information on the zero-point stability as the entire observational system is today.

We then calculated the SNR of our spectra using the flux over a 10-nm region centered at 600 nm. The SNR of our spectra exceeds 100 at 600 nm for almost all spectra taken during this period. Although there are some cases of low SNR, they did not strongly influence any of our analysis, and all the data have sufficient quality for the requested stability and instrument health checks via RV estimation. In essence, our RV precision is not limited by SNR, indicating that the night-to-night variations we observe are not a data-quality artifact. For the blue arm, we also estimated the SNR at around 500 nm and provided that information. It is important to remark, though, that the 500 nm region is much more populated with lines, and calculating the SNR via the fluxes will yield a somewhat lower SNR due to a lack of continuum. Even with that limitation, we provide the information for all users.

It is worth clarifying the meaning of "stability" and "precision" used throughout this paper. For stability: we mean the night-to-night variation on the calculated RV of the RV standard, including the entire GHOST system: telescope, instrument and all their parts (gratings, CCD, etc), full data reduction with DRAGONS (including wavelength calibration). Or, to put it simply: Is the estimated RV of a RV Standard the same over the course of different nights? The goal is to provide the PIs with information on their final reduced data. We do not use stability as it is typically used to describe the system itself and its ability to maintain a steady zero-point over a defined period of time (aka 'drift'). For precision: we use it in the context of the statistical precision of our cross-correlation function (see below).

\begin{figure}
\centering
\begin{minipage}[t]{0.49\linewidth}
\centering
\includegraphics[width=\linewidth]{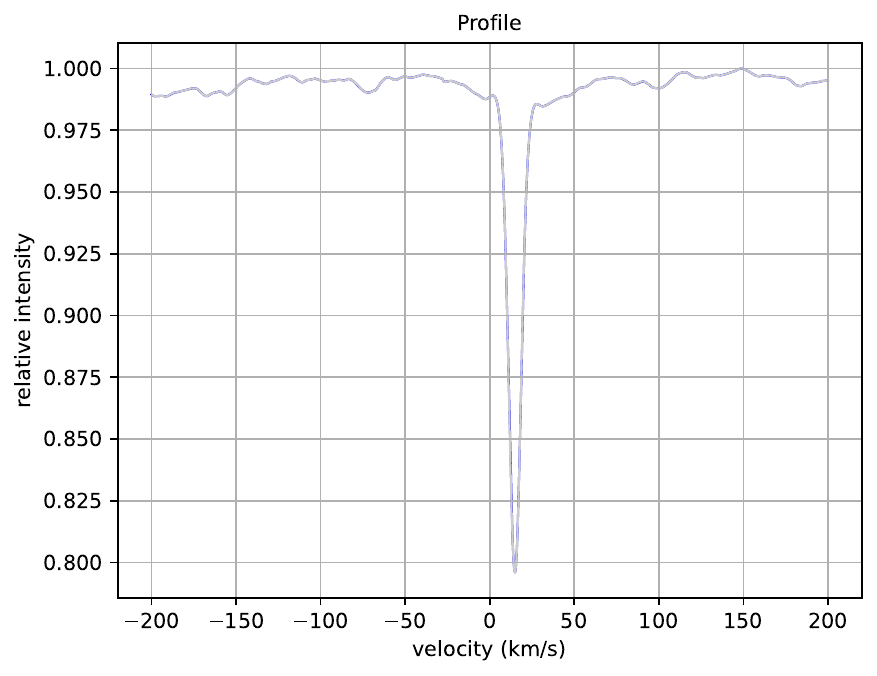}
\end{minipage}\hfill
\begin{minipage}[t]{0.49\linewidth}
\centering
\includegraphics[width=\linewidth]{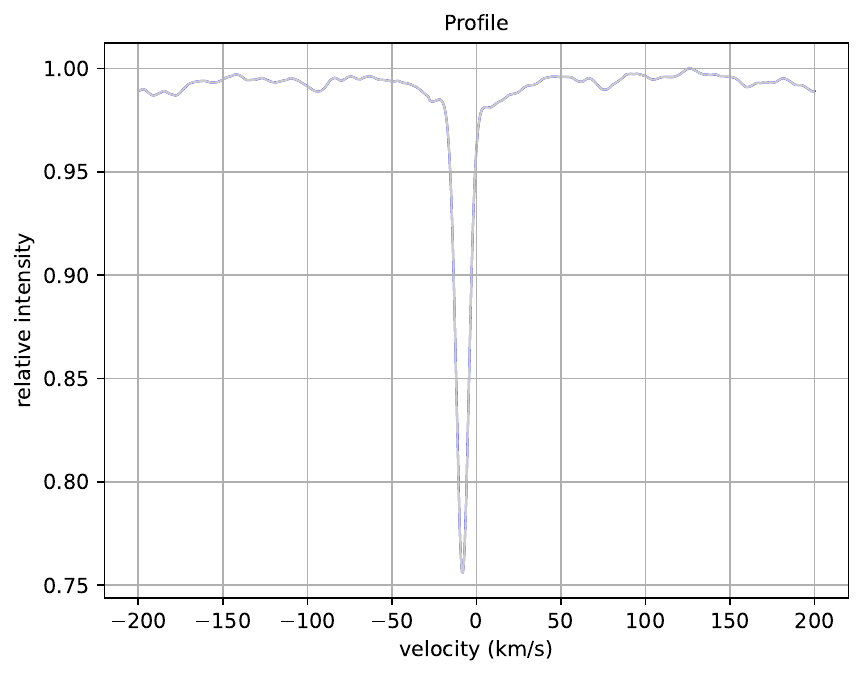}
\end{minipage}
\caption{ \label{fig:ccf}Result of the CCF applied to the red arm. The left panel shows the results of a spectrum taken on May 4th for HD 65907, and the right panel shows the results of the CCF applied to a spectrum of HIP 079636 taken on May 5th. In both cases it is clear that the solution is statistically significant (the uncertainty of the CCF fit in both cases is on the order of $40\, \mathrm{m\,s^{-1}}$). On the Y axis values near 1 correspond to velocities where the atomic line-masks falls on the continuum. The dip marks the velocity at which the mask lines up with the stellar absorption lines, so the CCF is the depth-weighted mean line profile of the star.} 
\end{figure}

Once the data is reduced, we use a cross-correlation function (CCF), implemented via the code \textit{iSpec} \citep{Blanco:2014A&A...569A.111B,Blanco:2019MNRAS.486.2075B}, to calculate radial velocities from the expected position of atomic features. The goal of our analysis was not to obtain the most accurate and precise measurements, but to track the stability of the system's RV solution and, by extension, its wavelength calibration. Thus, we started our analysis using two linelists: The Narval 370 - 1100 nm linelist, as implemented in \textit{iSpec}, and the HARPS G2 linelist. Neither of the linelists was specifically designed for GHOST's resolution or instrumental broadening/dispersion, etc. Therefore, we did not expect perfect accuracy in determining the RV of our standard stars. After a few trials, it was clear that both line lists yielded similar results. However, because the Narval linelist has more lines, the statistical precision of the CCF was higher, so we continued our analysis with it. We also removed lines in known blended regions and reduced the region over which our CCF is applied: in the blue arm, we estimate the RVs in the 450 - 540 nm region; in the red arm, our CCF is applied in the region between 540 - 700 nm. This was selected based on SNR of the region, linelist quality, telluric line contribution, and statistical precision after trying different combinations of spectral regions. An example of our CCF solution is shown in Figure \ref{fig:ccf}.

\section{Results}
\label{sec:results}

\subsection{Radial Velocity Stability}

\begin{figure}
\begin{center}
\begin{tabular}{c}
\includegraphics[width=\linewidth]{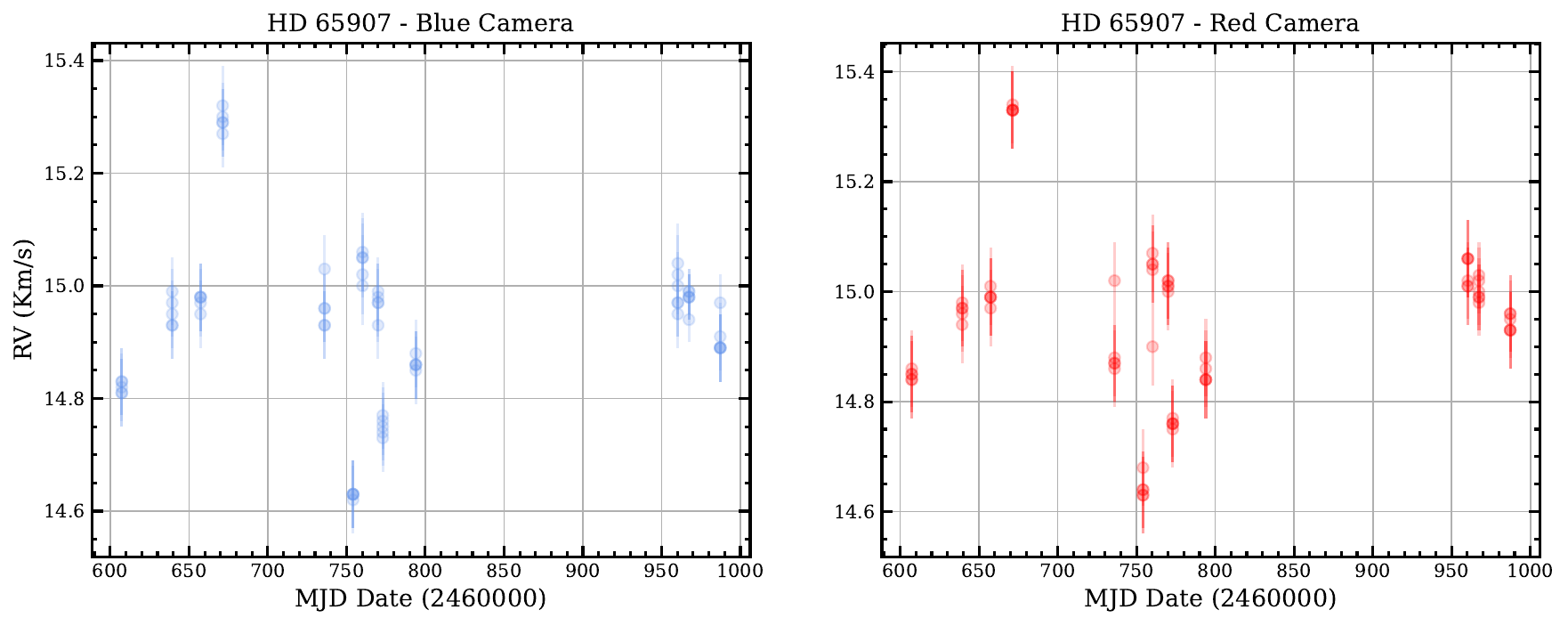}
\end{tabular}
\end{center}
\caption{ \label{fig:rv_2024_2026} Radial Velocities as a Function of Observing date (MJD (246000)) for HD 65907 on Standard Resolution mode. One can see a large day-to-day variation in the estimated RV. The mean estimated RV throughout the period was $\rm{RV}=14.93$ and $\rm{RV}=14.95$ $\mathrm{km\,s^{-1}}$, with a standard deviation of $\sigma=149$ and $\sigma=156$ $\mathrm{m\,s^{-1}}$, and a maximum difference of estimated RVs between two different epochs of up to $700$ and $710$ $\mathrm{m\,s^{-1}}$.} 
\end{figure}

In Figure \ref{fig:rv_2024_2026}, we show the estimated radial velocities of HD 65907 for the Standard Resolution case. The estimated RVs during the 2024-2026 period have a mean value of $\rm{RV}=14.93$ and $\rm{RV}=14.95$ $\mathrm{km\,s^{-1}}$, with a standard deviation of $\sigma=149$ and $\sigma=156$ $\mathrm{m\,s^{-1}}$, and a maximum difference of estimated RVs between two different epochs of up to $700$ and $710$ $\mathrm{m\,s^{-1}}$, for the blue and red arms, respectively. The High Resolution case has similar results, with $\rm{RV}=14.86$ and $\rm{RV}=14.89$ $\mathrm{km\,s^{-1}}$, with a standard deviation of $\sigma=102$ and $\sigma=117$ $\mathrm{m\,s^{-1}}$, and a maximum difference of estimated RVs between two different epochs of up to $380$ and $460$ $\mathrm{m\,s^{-1}}$ (blue and red arms, respectively).

During the same period, for HIP 079636, on Standard Resolution mode, we obtained a mean value of $\rm{RV}=-8.33$ and $\rm{RV}=-8.28$ $\mathrm{km\,s^{-1}}$, with a standard deviation of $\sigma=12$ and $\sigma=18$ $\mathrm{m\,s^{-1}}$, and a maximum difference of estimated RVs between two different epochs of up to $40$ and $40$ $\mathrm{m\,s^{-1}}$, for the blue and red arms. It is important to note that HIP 079636, in Standard Resolution mode, was observed only once during the period. Therefore, the above results represent the dispersion of sequential exposures and are not representative of night-to-night variations. It also reflects the statistical precision of our CCFs. For High Resolution mode, we found mean values of $\rm{RV}=-8.41$ and $\rm{RV}=-8.39$ $\mathrm{km\,s^{-1}}$, with a standard deviation of $\sigma=22$ and $\sigma=30$ $\mathrm{m\,s^{-1}}$, and a maximum difference of estimated RVs between two different epochs of up to $50$ and $70$ $\mathrm{m\,s^{-1}}$, for the blue and red arms, for spectra taken during two different nights. 

HD 65907 has a reported radial velocity of $\rm{RV}=14.96 \ \mathrm{km\,s^{-1}}$, and HIP 079636 has a reported radial velocity of $\rm{RV}=-8.29 \ \mathrm{km\,s^{-1}}$. For both stars, the statistical precision of the RV calculated from a single spectrum is on the order of $40 \ \mathrm{m\,s^{-1}}$. Based on the mean RV values and standard deviations reported above, we concluded that the accuracy of the instrument is better than $100 \ \mathrm{m\,s^{-1}}$ on any given night, but the night to night dispersion is higher than $150 \ \mathrm{m\,s^{-1}}$ and $100 \ \mathrm{m\,s^{-1}}$ for Standard and High Resolution modes, respectively. What these results mean is that on any given night, one needs to have a measurement of the RV zero point if one wants to have accuracy on their RV measurements better than (conservatively) $200$ and $150$ $\mathrm{m\,s^{-1}}$ for Standard and High Resolution modes. This is somewhat higher than suggested by the initial results \citep[instrument commissioning, ][]{Kalari:2024AJ....168..208K}. Therefore, for science cases requiring long-term stability (such as RV monitoring to confirm the presence of exoplanets), we recommend that observers always include a standard star observation in their nightly plan.

On any given exposure, the difference between the RV calculated using the blue and red arms is never larger than $20 \ \mathrm{m\,s^{-1}}$ for any of the analyzed stars and either resolution mode, therefore within the statistical uncertainties of our CCF. We do observe differences from Standard to High resolution modes. Those differences could be attributed to: 1) The linelist being used is the same on both modes, although ideally, if one is searching for higher accuracy, one should adapt the linelists carefully for instrumental resolution, if one aims for a meticulous RV analysis (which is out of the scope of our work); 2) We did not properly treat the red arm to account for tellurics, which could be playing a small role in the accuracy, given that there are regions affected by it in the range where we apply our CCF. That said, one can see from Figure \ref{fig:rv_2024_2026} that the blue and red arms agree extremely well across all observed epochs.

We can also show that, at any given night (epoch), spectra taken sequentially provide extremely precise RV measurements, as exemplified by HIP 079636 and the $12 \ \mathrm{m\,s^{-1}}$ standard deviation between the 9 spectra taken on the night of 07/29/2025. Therefore, for science cases that require short-term stability (such as planetary transits), GHOST's performance is better than previously reported \citep{Kalari:2024AJ....168..208K}. The precision of the sequential, within night observations also shows that the limiting factor is not the algorithm itself but external day-to-day variations affecting the telescope/instrumentation, such as changes in atmospheric conditions, or possible internal drifts.

All data on the RV standards are \href{https://drive.google.com/drive/folders/1y9NxY26KkXmqJ_oU1RkXMLzQ5rb6d30u}{public and available} to all users. Private communication with Anya Dovgal and Kim Venn indicated that they obtained consistent results based on their own analysis, which used a different methodology, relying on template fitting rather than atomic data, for data taken with the standard resolution mode.

\subsection{The 2026A RV Monitoring Campaign}
\label{us_ngo}

Given the differences between what was suggested from commissioning data, in terms of RV accuracy and precision (and reported in the instrument webpage), and what was found during the 2024-2025 period, for the period of 2026A (exclusively) it was decided during the Gemini Operations Working Group meeting, which includes the partner countries' NGOs (National Gemini Offices), that the observatory would provide the observation of a RV standard star every night that a program which requested RV measurements was observed. We matched the resolution mode (Standard or High) and performed the observation with 1x1 binning. This has been carried out since February 2026. For the 2026B semester and forward, PIs will be required to request the necessary RV Standards as part of their calibrations, as the updated information on the RV accuracy/precision is now available on the Gemini Website.

The US National Gemini Office \citep[US NGO;][]{Placco:2023JATIS...9a7003P} has, for 2026A, carried out the effort of re-reducing (using the same ARC constraint mentioned above) the Standard RV stars' data, calculating RVs via \textit{iSpec} (Section \ref{sec:methods}) and providing the users all of the data products and information necessary for PIs to make the best use of their GHOST data. We provide the \texttt{DRAGONS} reduced data products via our \href{https://drive.google.com/drive/folders/1y9NxY26KkXmqJ_oU1RkXMLzQ5rb6d30u?usp=sharing}{Google Drive} and a dedicated page in the US NGO Website (\href{https://noirlab.edu/science/programs/csdc/usngo/ghostrv}{https://noirlab.edu/science/programs/csdc/usngo/ghostrv}). In the Google Drive folder, users can find the final data product (\texttt{$\_$dragons.fits}) and the intermediary data product (\texttt{$\_$calibrated.fits}). We also provide the wavelength calibration results for each order in a PDF file. A log of all the data is included in the available spreadsheet.

In the 2026A semester we reduced and calculated radial velocities of 666 individual spectra, from February until July. Some of those spectra (56) were observed with a 2x2 binning, and we exclude them from further analysis, not to bias our results. We also only include spectra with SNR$>20$ to guarantee that SNR is not conditioning our results. Even though we do not include lower SNR and 2x2 spectra in this analysis, their reduced spectra and calculated RVs are also available for the users.

Therefore, we kept 600 spectra of three different stars: There are 192 Standard Resolution spectra (including both blue and red arms) of HD 65907, taken on 29 different nights, and 56 individual High Resolution spectra (including blue and red arms) taken on 8 different nights; HIP 079636 was observed 238 times using the Standard Resolution mode, on 40 different nights, and 102 High Resolution spectra on 14 different nights; We also have 12 spectra, taken on 2 different nights of HD 20794. As HD 20794 was only observed in 2 different nights, we remove it from further analysis as it does not have a sufficient baseline of observations to significantly contribute to this analysis.

When we first analyzed the results for 2026A, we noticed that on the night of 05/29/2026 the estimated RVs are considerably lower than what was estimated throughout the semester. For example, for HD 65907 the estimated RV was$\sim10.5$, which is 4 km/s lower than the expected RV. The GHOST science team identified a decline on the flux of the ARCS, starting on May 17th, and reaching the lowest on May 29th. We, therefore, remove the observations of May 29th as it is likely unreliable due to this flux decline.

\begin{figure}
\begin{center}
\begin{tabular}{c}
\includegraphics[width=\linewidth]{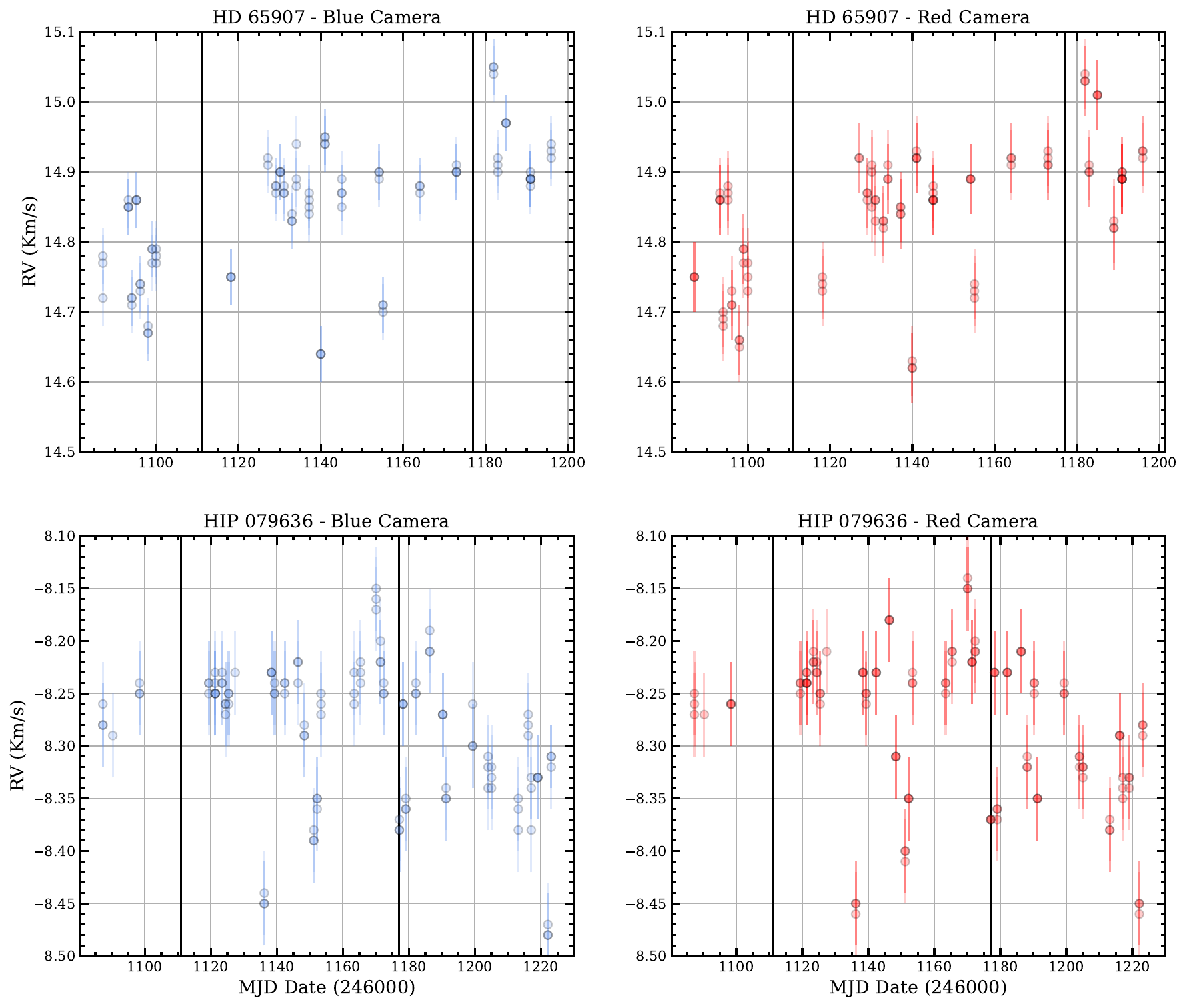}
\end{tabular}
\end{center}
\caption{ \label{fig:rv_2026} Radial Velocities as a Function of Observing date (MJD (246000)) for HD 65907 and HIP 079636 in Standard Resolution mode. One can see that the instrument is more stable than the historical data shown in Figure \ref{fig:rv_2024_2026}. For HD 65907 (upper panels) the mean estimated RV throughout the period was $\rm{RV}=14.85$ and $\rm{RV}=14.85$ $\mathrm{km\,s^{-1}}$, with a standard deviation of $\sigma=91$ and $\sigma=95$ $\mathrm{m\,s^{-1}}$, and a maximum difference of estimated RVs between two different epochs of up to $410$ and $420$ $\mathrm{m\,s^{-1}}$ (Blue and Red channels respectively). For HIP 079636 (lower panels) the mean estimated RV throughout the period was $\rm{RV}=-8.31$ and $\rm{RV}=-8.28$ $\mathrm{km\,s^{-1}}$, with a standard deviation of $\sigma=174$ and $\sigma=71$ $\mathrm{m\,s^{-1}}$, and a maximum difference of estimated RVs between two different epochs of up to $1.18$ $\mathrm{km\,s^{-1}}$ and $71$ $\mathrm{m\,s^{-1}}$ (Blue and Red channels respectively). The black lines represents the dates 2026-03-12, and 2026-05-17. The observed discontinuities are near 2026-03-12, which coincides with an intervention, and when the flux of the ARC lamp started to decline (see Table \ref{tab:ghost-interventions}, and Section \ref{sec:disc}).} 
\end{figure}

\begin{figure}
\begin{center}
\begin{tabular}{c}
\includegraphics[width=\linewidth]{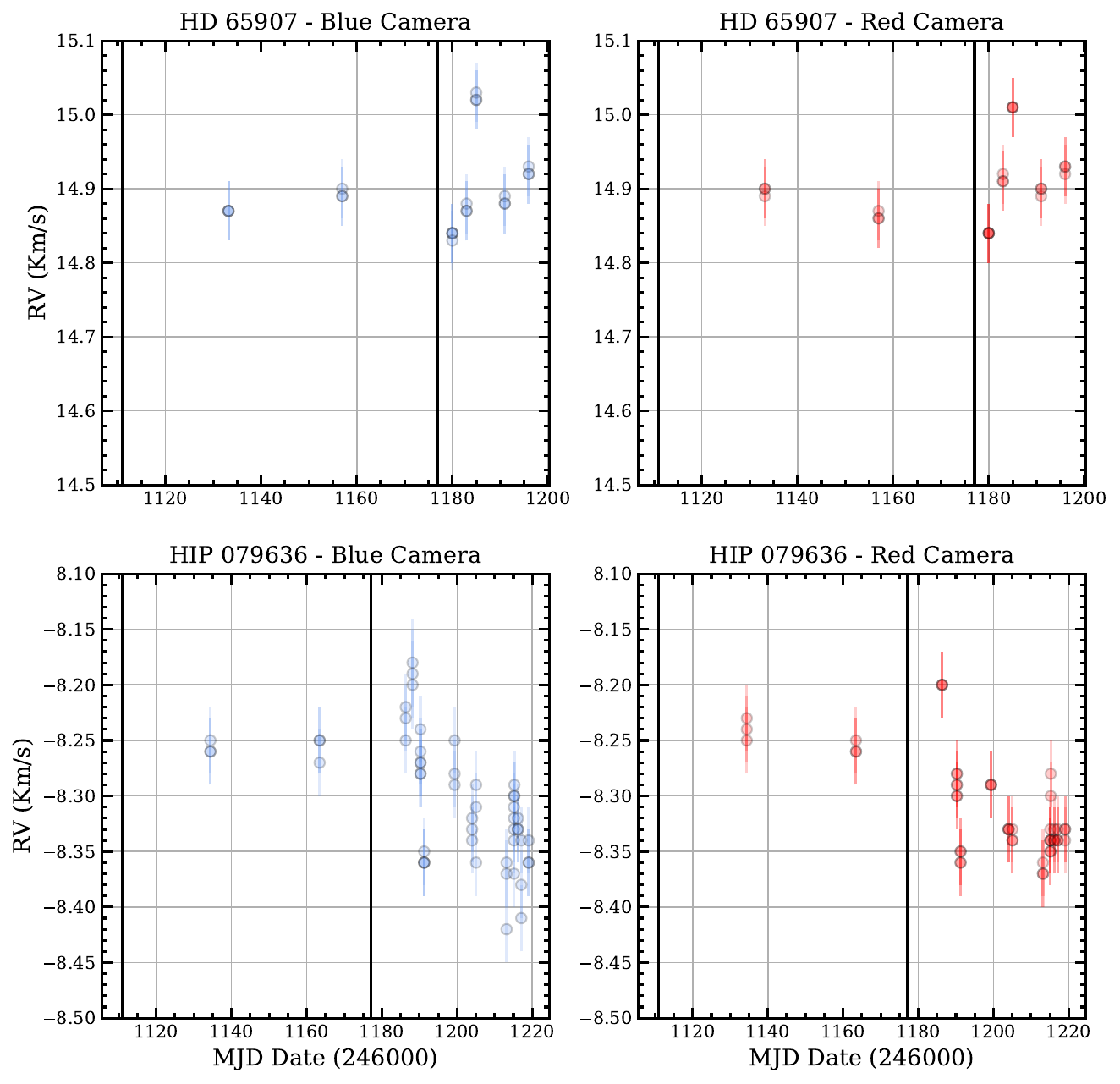}
\end{tabular}
\end{center}
\caption{ \label{fig:rv_highres_2026} Radial Velocities as a Function of Observing date (MJD (246000)) for HD 65907 and HIP 079636 in High Resolution mode. One can see that the instrument is more stable than the historical data shown in Figure \ref{fig:rv_2024_2026}. There is one larger discontinuity near 2026-03-12, which coincides with an intervention on the instrument. For HD 65907 (upper panels) the mean estimated RV throughout the period was $\rm{RV}=14.90$ and $\rm{RV}=14.90$ $\mathrm{km\,s^{-1}}$, with a standard deviation of $\sigma=56$ and $\sigma=51$ $\mathrm{m\,s^{-1}}$, and a maximum difference of estimated RVs between two different epochs of up to $200$ and $171$ $\mathrm{m\,s^{-1}}$ (Blue and Red channels respectively). For HIP 079636 (lower panels) the mean estimated RV throughout the period was $\rm{RV}=-8.30$ and $\rm{RV}=-8.28$ $\mathrm{km\,s^{-1}}$, with a standard deviation of $\sigma=55$ and $\sigma=105$ $\mathrm{m\,s^{-1}}$, and a maximum difference of estimated RVs between two different epochs of up to $240$ and $470$ $\mathrm{m\,s^{-1}}$ (Blue and Red channels respectively). The black lines represents the dates 2026-03-12, and 2026-05-17. On these dates we had an instrument intervention and when the flux of the ARC lamp started to decline (see Table \ref{tab:ghost-interventions}, and Section \ref{sec:disc}).} 
\end{figure}

We show the estimated RVs of the 2026 campaign (Standard Resolution mode) in Figures \ref{fig:rv_2026} and \ref{fig:rv_highres_2026}, and we summarize the results in Table \ref{tab:rvs_summary}. We present, for blue and red channels separately, the mean radial velocity during the period, the standard deviation of the RVs, and maximum RV difference in the period. Because of the known issue with the ARC between May $17_{\mathrm{th}}$ and May $31_{\mathrm{st}}$, we recalculate and present in Table \ref{tab:rvs_summary}, the mean velocities, standard deviations, and maximum differences, excluding all data taken during that period. Once again, the SNR of the data taken in this period is not a limiting factor for the analysis, as most are higher than 100 at 600 nm.

\begin{table}[ht]
\centering
\footnotesize
\caption{Summary of estimated radial velocities for the 2026 campaign.}
\label{tab:rvs_summary}
\begin{tabular}{ccc|ccc|ccc}
\hline
\hline
\textbf{Star} & \textbf{Resolution} & \textbf{N of} & \textbf{} & \textbf{Blue Channel} & \textbf{} & \textbf{} & \textbf{Red Channel} & \textbf{}\\
\textbf{} & \textbf{} & \textbf{Spectra} & \textbf{Mean RV} & \textbf{$\sigma \mathrm{RV}$} & \textbf{Max $\Delta \mathrm{RV}$} & \textbf{Mean RV} & \textbf{$\sigma \mathrm{RV}$} & \textbf{Max $\Delta \mathrm{RV}$}\\
\textbf{} & \textbf{} & \textbf{} & \textbf{$\mathrm{kms^{-1}}$} & \textbf{$\mathrm{ms^{-1}}$} & \textbf{$\mathrm{ms^{-1}}$} & \textbf{$\mathrm{kms^{-1}}$} & \textbf{$\mathrm{ms^{-1}}$} & \textbf{$\mathrm{ms^{-1}}$}\\
\hline
HD 65907 & Standard & $192$ & $14.85$  & $91$  & $410$  & $14.85$  & $95$ & $420$ \\
HD 65907 & High & $56$ & $14.90$ & $56$  & $200$ & $14.90$ & $51$ & $171$ \\
HIP 079636 & Standard & $238$ & $-8.31$ & $174$ & $1180$ & $-8.28$ & $71$ & $320$ \\
HIP 079636 & High & $102$ & $-8.30$ & $55$ & $240$ & $-8.29$ & $105$ & $470$\\
\hline
\multicolumn{7}{c}{\textbf{Excluding data between May $17_{\mathrm{th}}$ and $31_{\mathrm{st}}$}}\\
\hline
HD 65907 & Standard & $154$ & $14.83$  & $85$  & $310$  & $14.83$  & $88$ & $310$ \\
HD 65907 & High & $18$ & $14.90$ & $22$  & $60$ & $14.90$ & $26$ & $70$ \\
HIP 079636  & Standard & $196$ & $-8.29$ & $68$ & $330$ & $-8.28$ & $73$ & $320$ \\
HIP 079636  & High & $78$ & $-8.32$ & $44$ & $170$ & $-8.32$ & $37$ & $140$\\
\hline
\end{tabular}
\end{table}

\section{Discussion}
\label{sec:disc}

Our combined 2024-2026 Standard RV data indicates that the variation in the nightly zero-points exceeds the quoted precision in the early commissioning data \citep{Kalari:2024AJ....168..208K}. If we only include 2026A RV data, excluding data taken between May $17_{th}$ and May $31_{st}$, the standard deviation is consistent with what has been reported before. On the other hand, if we account for the maximum possible difference observed between two RV points the results are somewhat worse than what was presented during commissioning. This can be explained by a longer baseline of monitoring, that allows us to use the instrument under different conditions and is able to better capture all that could happen during real observing conditions under a large period of time.

The standard deviation of our data indicates that, conservatively, a PI should request a RV standard to calibrate their data if they wish to obtain precision better than $100 \ \mathrm{and} \ 200 \ \mathrm{m\,s^{-1}}$, for High and Standard Resolution modes respectively. If we were to exclude data from May, it can be pushed to $50 \ \mathrm{and} \ 100 \ \mathrm{m\,s^{-1}}$, as suggested during commissioning. This, however, is a best case scenario, as night-to-night variations can be larger than that in both cases, as indicated by the maximum $\Delta$RV. 

We highlight that although the night-by-night variations can be higher than the commissioning data suggested for instrument stability, the extended stability we now measure is fully consistent with the expectations from early design, for Standard and High Resolution modes, and all the science cases for which these modes were designed. The observed RV variation will, therefore, not have any negative impact in the scientific quality of GHOST data or proposed science cases. We also remind the reader that the ''Precision Radial Velocity Mode'' has not been commissioned and is not under study here.
Despite confirming that the instrument performs well and that all the science cases for which it was built are covered with the current setup (PRV excluded), we have taken some steps to study the possible sources of the night-to-night variations and whether or not we could improve the instrument performance. This is not to say that the sources of the variations could be corrected, if understood, as they could be intrinsic to the instrument as it is today. But there are variables that could influence such RV stability measurements and that are more easily verified or corrected. 

Our initial attempts tried to correlate the observed variations with instrument interventions. Interventions, in this context, mean any time the instrument was worked on, removed from the telescope and returned to telescope. A log of such interventions in 2025/2026 is included in Table \ref{tab:ghost-interventions}. We tried correlating those dates with the observed variations, and the only clear difference we found was after the intervention on 2026-03-12 and the ARC issue in May 2026. In Figure \ref{fig:rv_2026} those dates are represented as black vertical lines, and we can see that after those dates the measured RVs have been consistently higher, albeit with small differences, for both standard stars. 

The spectrograph resides within a thermally regulated enclosure, stabilized at 20°C by 24 heating panels. As noted in the intervention table, the only events that affected RV stability were those that required opening this outer enclosure. For example, during the March 2026 intervention on the Slit Viewing Camera, opening the enclosure disrupted the thermal equilibrium of the bench and optics. Once the work was completed and the heating resumed, it took several days for the internal air and optics to reach a stable equilibrium at 20°C again. As mentioned previously, on May 17$_{th}$ the ARC lamp began to decline in flux and that has strongly (as expected) influenced wavelength calibration and, therefore, the estimated radial velocities, as the calibration.

\begin{figure}
\begin{center}
\begin{tabular}{c}
\includegraphics[width=\linewidth]{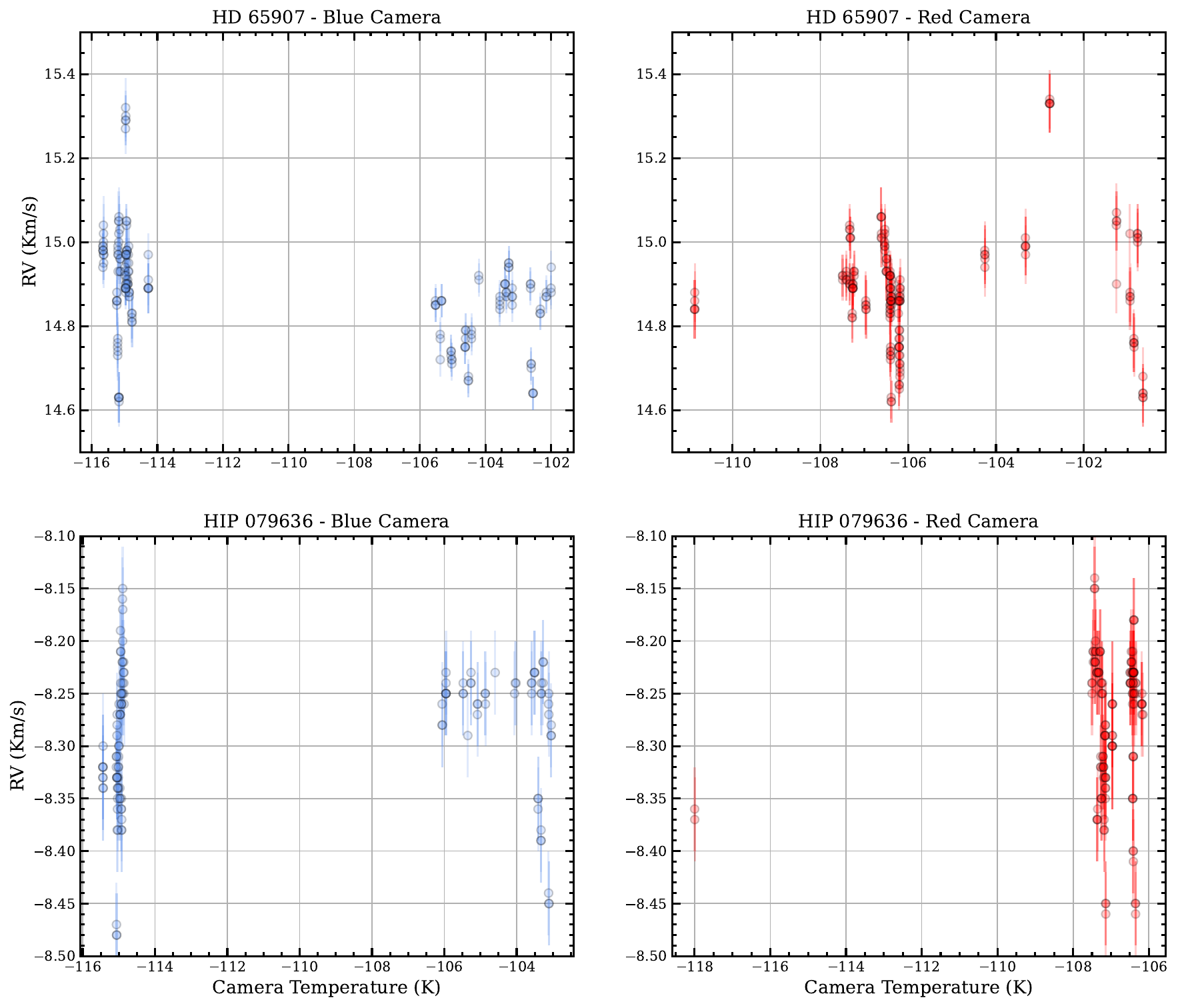}
\end{tabular}
\end{center}
\caption{ \label{fig:rv_cam_temp}Radial Velocities of the Standard Resolution mode as a function of Camera Temperature. We can see that the observed variations are not directly correlated with the cameras' temperatures, which are quite stable.} 
\end{figure}

\begin{figure}
\begin{center}
\begin{tabular}{c}
\includegraphics[width=\linewidth]{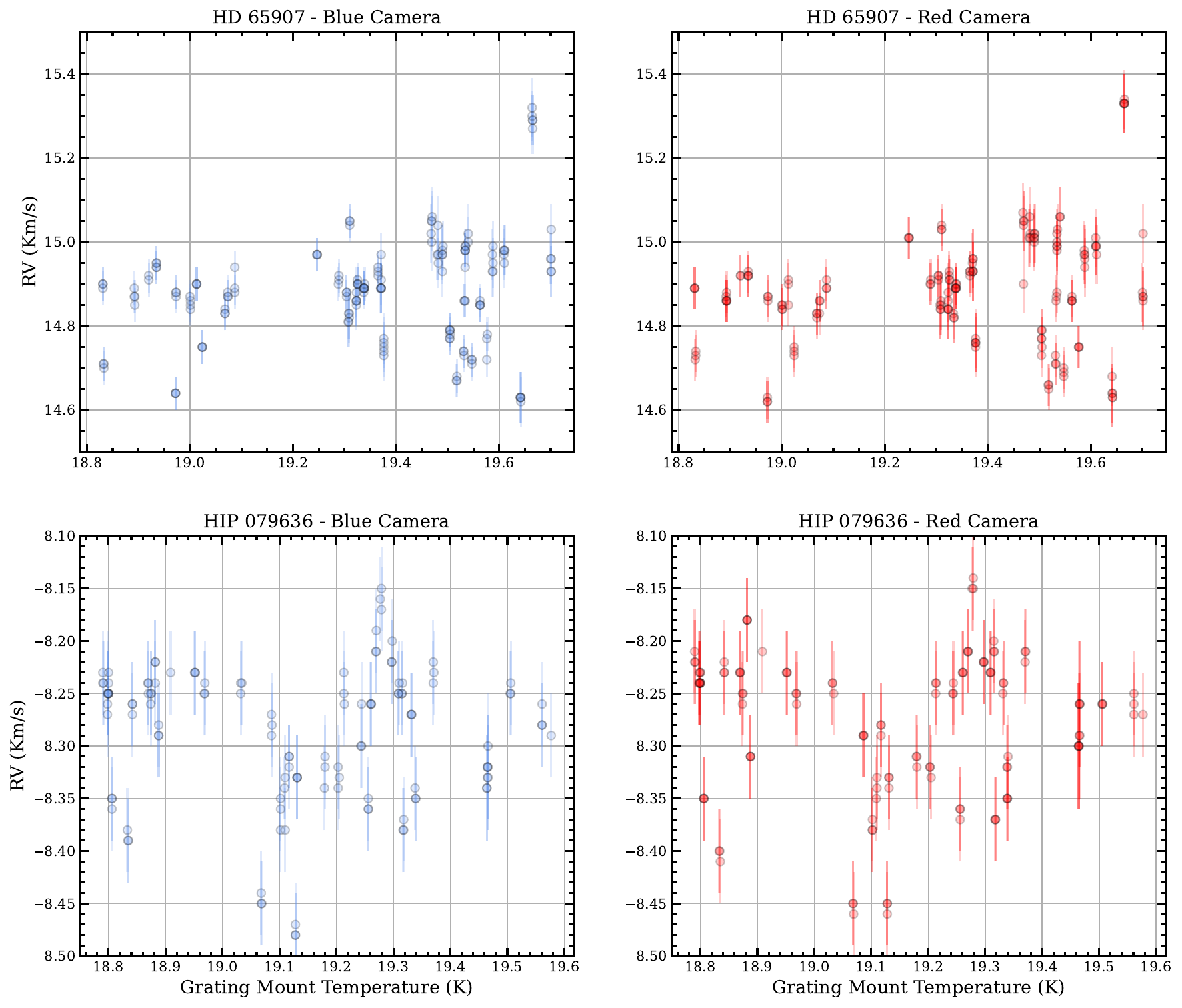}
\end{tabular}
\end{center}
\caption{ \label{fig:rv_grat_temp}Radial Velocities of the Standard Resolution mode as a function of Grating Mount Temperature. We can see that the observed variations are not directly correlated with the Temperature, which is quite stable.}
\end{figure}

\begin{figure}
\centering
\begin{minipage}[t]{0.49\linewidth}
\centering
\includegraphics[width=\linewidth]{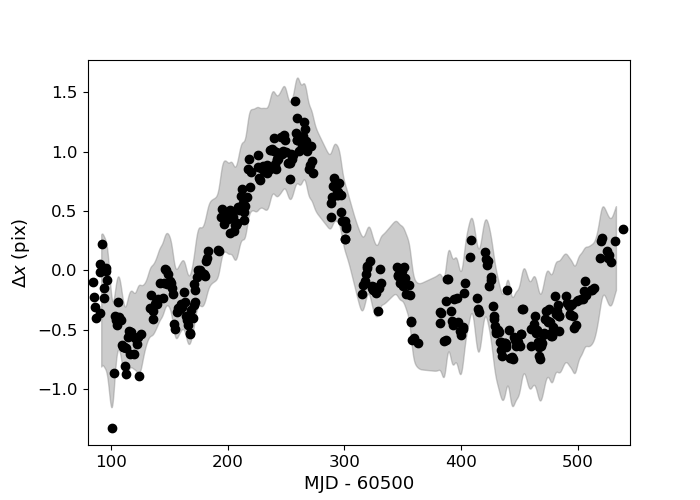}
\end{minipage}\hfill
\begin{minipage}[t]{0.49\linewidth}
\centering
\includegraphics[width=\linewidth]{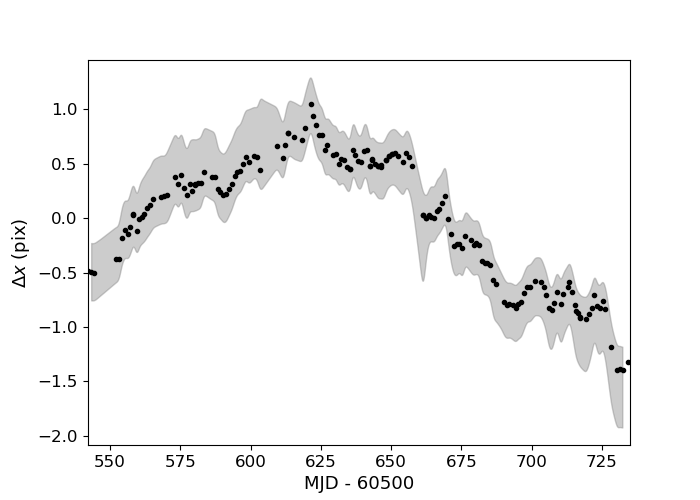}
\end{minipage}
\caption{\label{fig:arc_pix}We display the pixel-to-pixel variation of an ARC line as a function of time (black points). The gray background is a band that contains all data points for all analyzed lines. The left panel shows data for 2025, and the right panel shows data for 2026 (through May 5th). The observed structure is due to the seasons and properly corrected for during data reduction.}
\end{figure}

In Figures \ref{fig:rv_cam_temp} and \ref{fig:rv_grat_temp}, we show that there is no correlation between the RVs and their variations and either the camera temperatures or the grating mount temperatures. We also investigated whether the variabilities are correlated with changes in ARC observations. As part of daily instrument checks, we assess variations in the positions of eight specific lines from the ThAr lamp taken in the morning relative to their historical values. The algorithm used to determine the line positions does not rely on proper reduction, but instead, it identifies the peak position of a collapsed one-dimensional line profile, so it presents an independent test. In Figure \ref{fig:arc_pix} we display as black points the pixel-to-pixel variation of an ARC line as a function of time, while the gray background is a band containing all data points for all lines analyzed. The left panel shows data for 2025, and the right panel shows data for 2026 (through May 5th). The observed structure is due to seasonal effects and does not affect the wavelength calibration. The ARC reduced data corrects for the observed differences, and there is no significant variation in pixel position to explain the large RV variations observed, particularly in 2025. Therefore, we can conclude that this is also not the culprit for the observed variations.

\begin{figure}
\begin{center}
\begin{tabular}{c}
\includegraphics[width=0.5\linewidth]{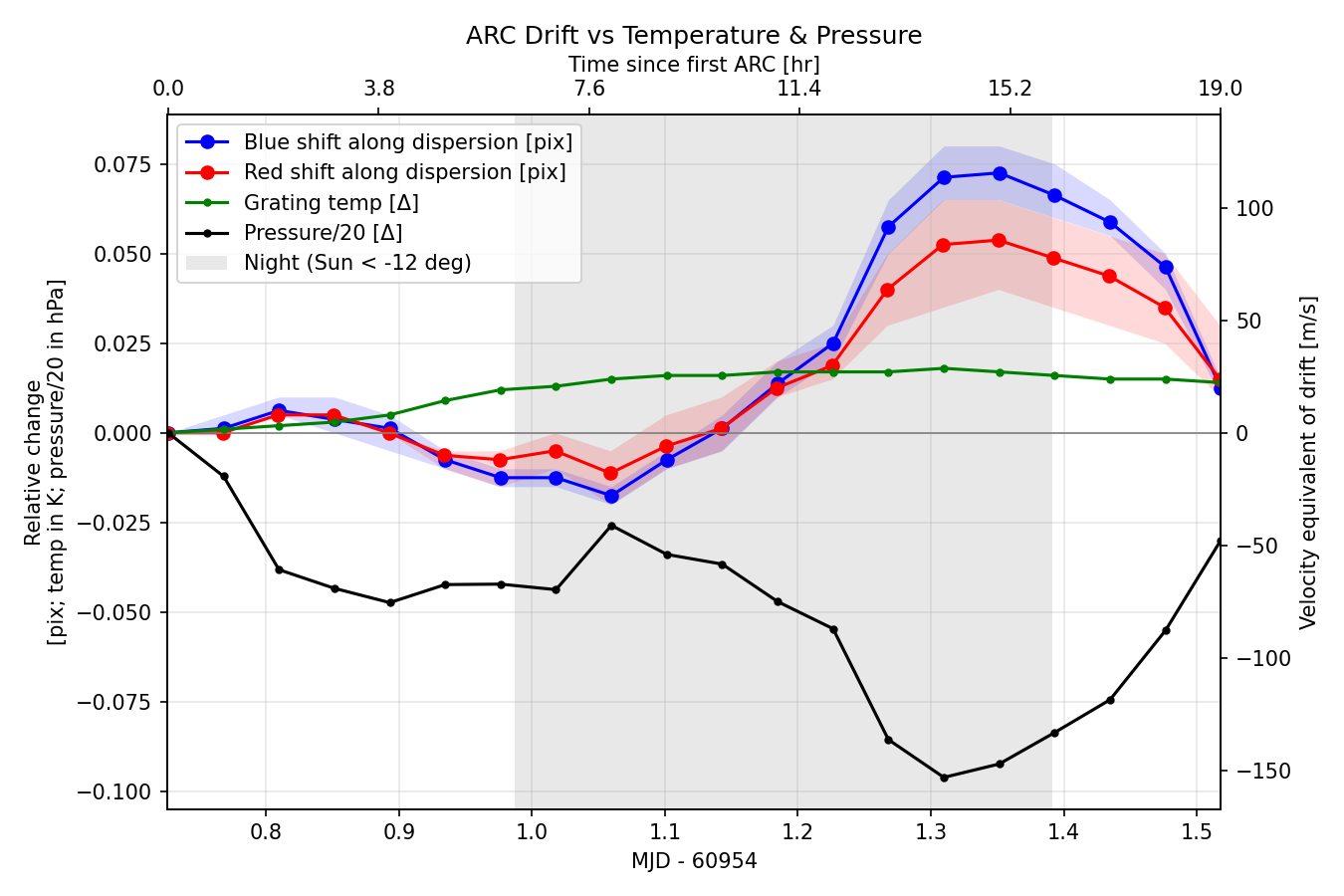}
\includegraphics[width=0.5\linewidth]{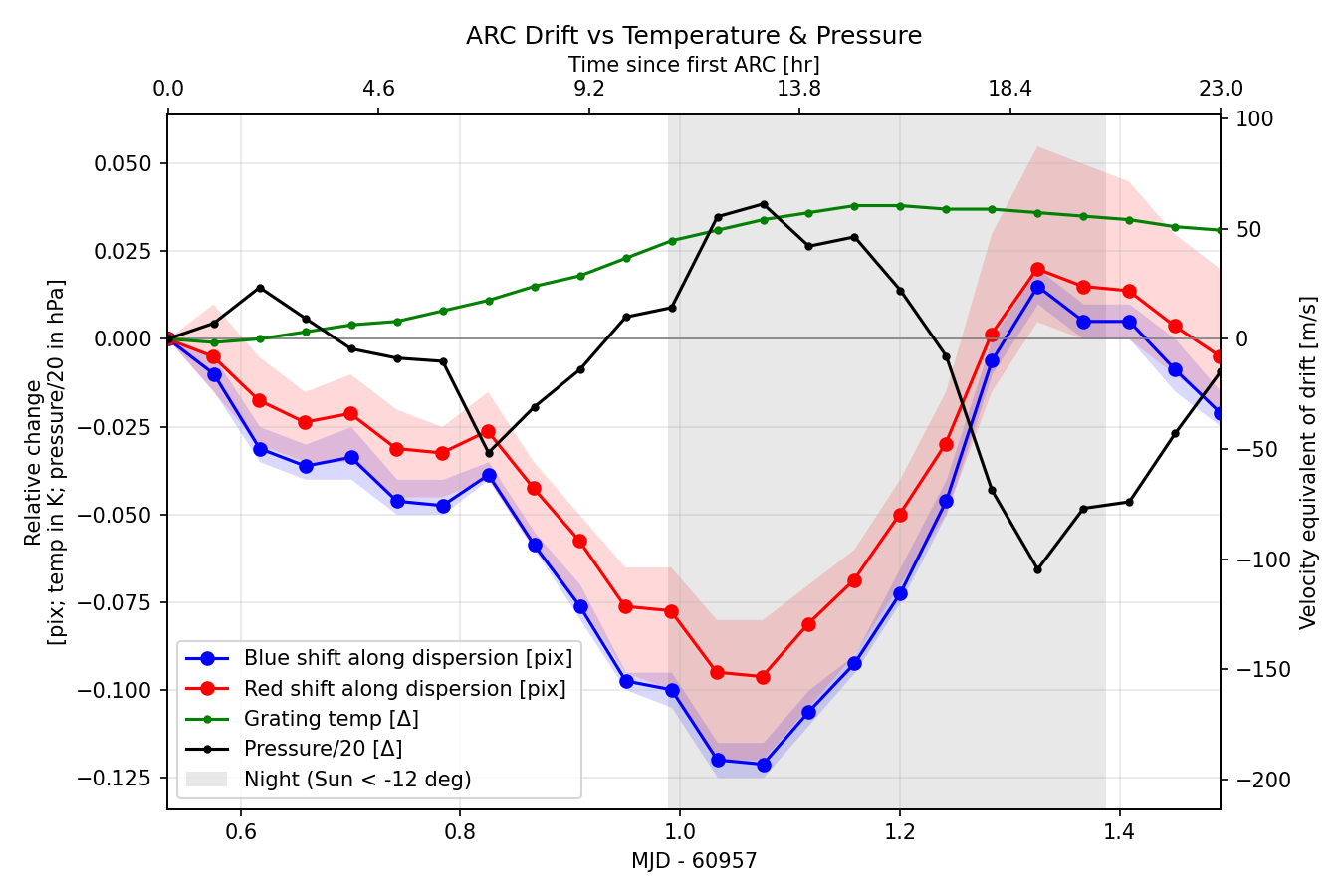}
\end{tabular}
\end{center}
\caption{ \label{fig:internal_drift}Relative spectral shifts measured from repeated internal ThXe ARC exposures over periods of approximately 20--23 hours (left: 2025 October 6--7; right:2025 October 9--10). The blue and red points show the mean shift of the four amplifier quadrants in the blue and red detectors, respectively. The shaded bands show the range among the quadrants. The green and black curves show the relative variation of the grating mount temperature (K) and of the outer enclosure pressure(hPa, divided by 20 for display). The grey background marks nighttime. The right axis gives the velocity equivalent of the drift. The drift reaches 0.07--0.14 pixels ($\approx$110-- 220$\mathrm{m\,s^{-1}}$), and follows the enclosure pressure. } 
\end{figure}

\begin{figure}
\begin{center}
\begin{tabular}{c}
\includegraphics[scale=0.65]{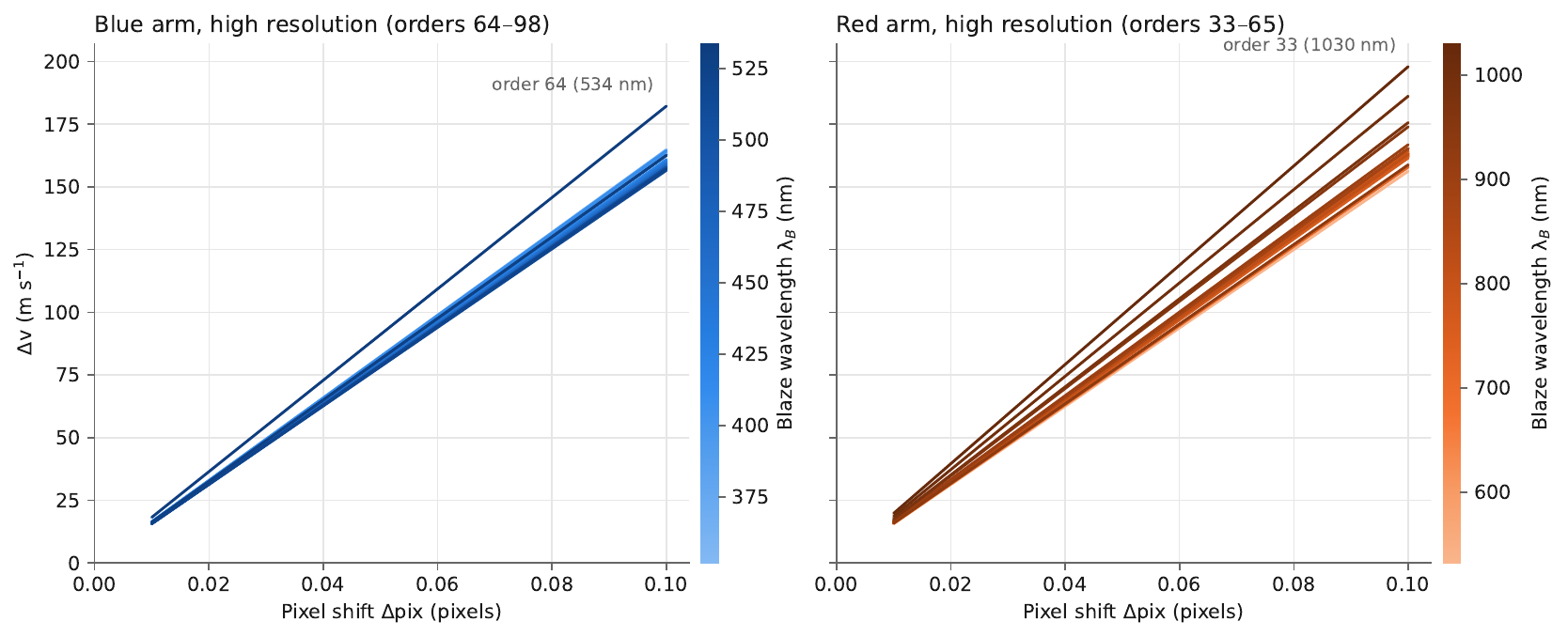}
\end{tabular}
\end{center}
\caption{ \label{fig:drift_vs_velocity}Velocity variation as a function of pixel drift for each one of GHOST's orders. The color coding indicates the wavelength of the center of each order. Blue arm is shown in the left panel and red arm in the right panel. The plots are done for the High Resolution case, but the differences between high and standard resolutions are very small, and the conclusions are the same. The calculations were done using the sampling pixels per resolution element for each order, and the reciprocal linear dispersion (RLD), as published in Table 5 of the GHOST's science verification paper \citep{McConnachie:2024PASP..136c5001M}. We can see that for large pixel variations, the velocity changes are on the order of the precision } 
\end{figure}

Finally, we investigated the short-term stability of the spectrograph using repeated exposures of the internal ThXe ARC lamp over approximately 20--23 hours (Figure \ref{fig:internal_drift}). Figure \ref{fig:internal_drift} shows pixel drifts of the blue and red arms, along with the Grating Temperature and the Outer Enclosure pressure. We found that there is pressure-driven pixel drift in the data. The shifts are small in pixel space but could be responsible for our observed variations. Using the sampling pixels per resolution element, and the reciprocal linear dispersion (RLD), for each order, as published in Table 5 of the GHOST's science verification paper \citep{McConnachie:2024PASP..136c5001M}, we calculated the dispersion (in velocity) per 0.01 pix at each order. Our results are displayed in Figure \ref{fig:drift_vs_velocity}, and the velocity variation is also shown in Figure \ref{fig:internal_drift}. The velocity variation is on the order of $\sim16$ m/s per 0.01 pixel. From Figure \ref{fig:internal_drift}, we see that the worst-case scenario represents a velocity shift of up to $\sim220$ m/s, higher than our observed zero-point variations. Therefore, pressure-driven pixel drift between the science exposures and the ARC observations could be the main contributor to the observed variations.

We acknowledge once again that the experiment and analysis presented here were designed to measure the absolute accuracy of radial velocity measurements for two sources using standard data reduction and observations, rather than identifying any cause of changes in the underlying spectrograph stability. Therefore, it is not an unexpected outcome that we were not able to identify the exact source of the nightly zero point variation across epochs. 

We remind the reader that the goal of this study is to provide PIs with information to calibrate their data, and is not a deep study on the instrumental reasons that could be responsible for the observed variations. It is also important to reinforce, once again, that GHOST is performing as expected for Standard and High Resolution modes and it is able to fully complete all science cases for which it was designed.

\begin{deluxetable*}{l p{0.43\textwidth} p{0.43\textwidth}}
\tablecaption{GHOST's recent interventions log.\label{tab:ghost-interventions}}
\tabletypesize{\footnotesize}
\tablehead{
\colhead{Date} & \colhead{Activity} & \colhead{Thermal impact}
}
\startdata
2024-10-14 & Thermal cycle for both dewars & Thermal equilibrium lost in the bench. \\
2024-11-18 & GHOST Cassegrain Unit installation after laser run. & No work on dewars; no thermal equilibrium lost in the bench.\\
2025-01-16 & GHOST Cassegrain Unit installation after laser run. & No work on dewars; no thermal equilibrium lost in the bench.\\
2025-02-19 & GHOST checks after visiting instrument run. & No work on dewars; no thermal equilibrium lost in the bench.\\
2025-04-22 & GHOST Cassegrain Unit installation after laser run. & No work on dewars; no thermal equilibrium lost in the bench.\\
2025-05-19 & GHOST Cassegrain Unit installation after laser run. & No work on dewars; no thermal equilibrium lost in the bench.\\
2025-06-16 & GHOST Cassegrain Unit installation after laser run. & No work on dewars; no thermal equilibrium lost in the bench.\\
2025-07-28 & GHOST checks after the A\&G shutdown. & Thermal cycle in both dewars; thermal equilibrium lost in the bench.\\
2025-11-07 & GHOST Cassegrain Unit removed. & No thermal cycle and no loss of thermal equilibrium in the bench.\\
2026-03-12 & Problems with the panel heaters. & Thermal equilibrium of the spectrograph was lost; no thermal cycle in the dewars.\\
2026-04-27 & GHOST maintenance shutdown. & Thermal cycle for both dewars; Thermal equilibrium lost in the bench. \\
\enddata
\end{deluxetable*}

\section{Conclusions}
\label{sec:conc}

The GHOST science team began a Standard RV star-measurement effort to monitor instrument health and stability in early 2025. Using data taken throughout the year, along with data going back to the late 2024 GHOST run, our larger measurement baseline allowed us to identify variations on the RV zero-points that were larger than those reported by early commissioning data (variations of up to $100 \ \mathrm{and} \ 200 \ \mathrm{m\,s^{-1}}$ versus $50 \ \mathrm{and} \ 150 \ \mathrm{m\,s^{-1}}$ from commissioning - High and Standard Resolutions, respectively), which were shared with the community via both the commissioning paper and the Gemini Website. 

Because the Gemini community has been heavily using GHOST for programs requiring RV measurements, it was decided that for the 2026A semester, Gemini would provide RV standards whenever an observation of a GHOST program that mentioned using RV measurements was done. This provided a large amount of continuously taken RV standard data for us to reanalyze. 

The data show better stability than last year's results, but with possible night-to-night variations larger than those initially reported during commissioning. We, therefore, recommend (conservatively) that users who require accuracy on their RV measurements to be better than $150 \ \mathrm{and} \ 200 \ \mathrm{m\,s^{-1}}$ (High and Standard resolution modes, respectively) to observe an RV standard star along with their programs moving forward (26B and beyond). We also recommend that the standard stars observations should be taken together with the science observations to avoid internal drift variations over a long period.

As to the origin of the observed variations: From our analysis, the observed variations are likely pressure-driven, as shown in our pixel drift analysis. It is also possible that work that destabilizes the internal thermal equilibrium can also change the zero point, as seen on March 12th, 2026, but there are still data points that can't be fully explained by these events. We also show the influence on the flux of the ARC on the wavelength calibration, and the importance of its monitoring (which we have in place via daytime checks).

Further investigation of environmental effects on instrumental drift, particularly changes in temperature and pressure between science observations and wavelength calibrations, may help improve the RV zero-point stability.

Finally, we conclude that GHOST's performance on the commissioned Standard and High Resolution modes are consistent with what is expected for such an instrument, and the RV stability is sufficient for the science cases outlined in both GHOST's design papers and commissioning \citep{Ireland:2012SPIE.8446E..29I,McConnachie:2022NatAs...6.1491M,McConnachie:2024PASP..136c5001M,Kalari:2024AJ....168..208K}.

\begin{acknowledgments}
We acknowledge the contribution of the science operations team at Gemini, in particular the night operators and observers who took the data used in this work, as well as the queue coordinators who put together the observing plan for the nights.
All data reduction in this work was performed using the publicly available \href{https://www.gemini.edu/observing/phase-iii/reducing-data/dragons-data-reduction-software}{\textit{DRAGONS}} pipeline \citep{Labrie:2023RNAAS...7..214L}. All data used in this work is available in the Gemini US NGO \href{https://drive.google.com/drive/folders/1ctMdwNuT19U4RNsHYL9ZFFlyjQRPfP7W?usp=sharing}{Google Drive}. We include final and intermediary data products and a log of all the data and RV measurements used in this work. For data analysis, we used the Python spectral analysis code \textit{iSpec} \citep{Blanco:2014A&A...569A.111B, Blanco:2019MNRAS.486.2075B}, publicly available at \href{https://www.blancocuaresma.com/s/iSpec}{https://www.blancocuaresma.com/s/iSpec} along with standard, publicly available, Python packages NumPy, Astropy, Scipy, and Matplotlib.
\end{acknowledgments}

\begin{contribution}

HR designed the experiment, analyzed the RV data, and wrote the paper. RR was responsible for the analysis of the raw arcs, and a large portion of the observations and writing the first draft of the paper. VP was responsible for early data reduction and design of the experiment. JH is the instrument scientist, analyzed data from the drift test and experiment design. The remaining authors contributed equally as part of the GHOST team, and contributions to the text of the paper.


\end{contribution}

%
\facilities{Gemini South(GHOST)}

\software{astropy \citep{2013A&A...558A..33A,2018AJ....156..123A,2022ApJ...935..167A},  
    iSpec \citep{Blanco:2014A&A...569A.111B,Blanco:2019MNRAS.486.2075B},
    DRAGONS \citep{Labrie:2023RNAAS...7..214L}}


\bibliography{PASPsample701}{}
\bibliographystyle{aasjournalv7}



\end{document}